\documentclass[aps,prx,twocolumn,superscriptaddress,nofootinbib,floatfix]{revtex4-2}

\usepackage{amsmath,amssymb}
\usepackage{physics}
\usepackage{siunitx}
\usepackage{graphicx}
\usepackage[colorlinks=true,linkcolor=blue,citecolor=blue,urlcolor=blue]{hyperref}

\graphicspath{{figures/}}

\newcommand{\mean}[1]{\langle #1 \rangle}

\begin{document}

\title{Hamiltonian engineering on Rydberg atom arrays with sub-ensemble controls}

\author{Alessandro Santini}
\affiliation{Pasqal SAS, 24 rue Emile Baudot -- 91120 Palaiseau, Paris, France}

\author{Harold Erbin}
\affiliation{Pasqal SAS, 24 rue Emile Baudot -- 91120 Palaiseau, Paris, France}

\author{Guillaume Villaret}
\affiliation{Pasqal SAS, 24 rue Emile Baudot -- 91120 Palaiseau, Paris, France}

\author{Vittorio Vitale}
\affiliation{Pasqal SAS, 24 rue Emile Baudot -- 91120 Palaiseau, Paris, France}

\date{\today}

\begin{abstract}
  We present a practical protocol to engineer the interaction graph of Rydberg atom arrays, where the native couplings are fixed by the atomic positions. The protocol requires only the periodic driving of a few sub-ensembles of atoms, each with its own piecewise-constant Rabi frequency, and no site-resolved control. In the average Hamiltonian, each bond is weighted by the fraction of the period in which its two sites rotate at the same rate. For the van der Waals Ising interaction, a two-window protocol on the square lattice realizes a frustrated $J_1$-$J_2$-$J_3$ spin model, with a frustration ratio set by the window duration. We then adapt the protocol to realistic hardware. A sign reversal of the drive and a time-symmetric ordering of the windows remove the leading Floquet correction.
  We design the waveforms for the finite bandwidth of the modulators, and we quantify the effects of position disorder and amplitude noise. Exact simulations of a $4\times4$ register with filtered pulses and the noise parameters of current devices confirm the effective description. The construction can be extended to any two-body spin Hamiltonian under periodic local controls, and to arbitrary sub-ensembles and control windows.
\end{abstract}

\maketitle

\section{Introduction}
\label{sec:intro}
\begin{figure}[t]
  \centering
  \includegraphics[width=\columnwidth]{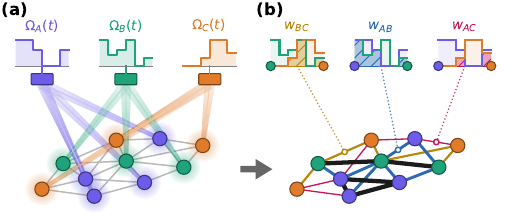}
  \caption{Sub-ensemble control of a Rydberg register.
    (a) Atoms at arbitrary positions, with native couplings $J_{ij}$ set by
    their distances, are grouped into sub-ensembles $A$, $B$ and $C$. Each
    sub-ensemble is addressed by its own laser, whose Rabi frequency
    $\Omega_s(t)$ is a piecewise-constant periodic function of period $T$.
    (b) Averaged over one period, the interaction on every bond is
    multiplied by the weight $w_{ij}$, the period average of the cosine of the
    phase difference accumulated by its two sites. The register is unchanged, but bonds
    within a sub-ensemble
    and between different sub-ensembles acquire different couplings
    $J_{ij}w_{ij}$, set by the piecewise drives.}
  \label{fig:concept}
\end{figure}

The simulation of the dynamics of interacting quantum many-body systems is a hard problem for classical computers~\cite{Feynman1982,SchuchPRL2008}. The dimension of the Hilbert space
grows exponentially with the number of particles, and numerical methods
have strong limitations in many relevant regimes~\cite{TroyerWiese2005,Schollwock2011,StoudenmireWhite2012,Paeckel2019,Daley2022,Collura2024}. Quantum simulators offer a solution to
this problem by implementing the Hamiltonian of interest in a
controllable quantum
system~\cite{Lloyd1996,CiracZoller2012,GeorgescuRMP2014}.
Many-body Hamiltonians realized in experiments are useful for several
applications, from the study of strongly correlated systems~\cite{BlochNatPhys2012,BlattRoos2012,GrossBloch2017,BrowaeysLahayeReview,MonroeRMP2021,Altman2021},
to the simulation of quantum materials~\cite{leclerc2026one,Mazurenko2017,TarruellSanchezPalencia2018,BauerChemRev2020,Clinton2024} and quantum-enhanced
sensing~\cite{DegenRMP2017,PezzeRMP2018,chen2026quantum,musso2026quantum}

The capabilities of a quantum simulator depend on the set of
Hamiltonians that it can realize. Different models of strongly
correlated quantum matter have different interaction graphs, ranges and anisotropies, and it is not practical to build a dedicated system for each of them. It is therefore important to be able to engineer a large class of interactions in the same experimental setup, in a programmable way~\cite{ChoiPRX2020,GongVottoChoi2026}.

Arrays of neutral atoms in optical tweezers are among the most
promising platforms for this purpose. The atoms can be arranged in
almost arbitrary geometries and they interact strongly when excited to
Rydberg states~\cite{BrowaeysLahayeReview}. This already allowed the study of
quantum magnets and spin liquids with hundreds of
atoms~\cite{SchollNature2021,Ebadi2021,Semeghini2021}; however, their native
couplings are fixed by the interatomic distances.
Van der Waals interactions yield Ising-type couplings proportional to
$r_{ij}^{-6}$~\cite{BernienNature2017}, while resonant dipole exchange
provides an XY interaction proportional to $r_{ij}^{-3}$~\cite{BarredoXYPRL2015}.
Therefore, although these interactions support a wide
range of many-body phenomena, their fixed spatial dependence restricts
the interaction graphs and anisotropies that can be realized directly.

Periodic driving provides a route to modifying native interactions.
Global pulse sequences, inspired by solid-state nuclear magnetic
resonance, can transform dipolar exchange into effective XXZ and
Heisenberg interactions~\cite{WaughHuberHaeberlen,
  ChoiPRX2020,GeierScience2021,SchollXXZPRXQuantum2022}. Such global
controls act identically on every spin and can change the symmetry of the interaction without modifying the relative weights of different bonds, unless field gradients are added~\cite{AjoyCappellaro2013}. Site-resolved
control offers greater flexibility~\cite{DoddNielsen2002,VottoZeiherVermersch2024,NishadPRA2023}, but designing and implementing a
separate control sequence for every atom becomes increasingly demanding as the register grows.

Between these two limits lies sub-ensemble control, where a few groups of atoms are driven independently. This capability is available
on current neutral-atom platforms through spatially patterned detuning and global amplitude control~\cite{OmranScience2019,BornetPRL2024,deOliveiraPRXQuantum2025}, as well as through architectures employing distinct
atomic species~\cite{SinghPRX2022}. Understanding the range of Hamiltonians accessible with such restricted control is therefore a fundamental and practical question~\cite{GongVottoChoi2026}.

Here we apply sub-ensemble control to reshape the effective interaction graph without requiring independent control of every site (Fig.~\ref{fig:concept}).
The central idea is to divide a control period into a small number of
windows and assign different drive amplitudes to different sub-ensembles. In the rotating frame, the interaction on a bond is
weighted by the period average of the cosine of the phase difference accumulated by its
two sites.

We showcase this construction for the Ising-like Hamiltonian realized by Rydberg atoms under transverse Rabi control, and we develop a
two-window protocol on a bipartite lattice. It produces an effective
frustrated $J_1$-$J_2$-$J_3$ model~\cite{ChandraDoucot1988,MambriniPRB2006,ChanJiangChen2023,SavaryBalents2017} whose frustration ratio is controlled
by the window duration. The same principle extends to lattices with more sublattices and to protocols with additional windows (Appendix~\ref{app:windows}).

The construction is based on average Hamiltonian theory, so its accuracy depends on the control period relative to the interaction timescale. We analyze the leading Floquet-Magnus corrections and quantify the effects of
finite control bandwidth, atomic-position disorder, and drive-amplitude
errors.

The paper is organized as follows. Section~\ref{sec:theory} develops
the framework for an arbitrary two-body spin Hamiltonian.
Section~\ref{sec:ising} specializes it to the Rydberg Ising-like Hamiltonian,
derives the two-window protocol and the resulting $J_1$-$J_2$-$J_3$
model on the square lattice. Section~\ref{sec:hardware} establishes the
validity of the effective description and quantifies the principal
sources of noise. Section~\ref{sec:numerics} benchmarks the protocol by
exact simulation of a $4\times4$ register, in the ideal case and under
noise. In Sec.~\ref{sec:conclusion} we draw our conclusion. The appendix extends the window protocols to more sublattices and windows.

\section{Hamiltonian engineering for arbitrary spin models}
\label{sec:theory}

Let us consider a register of $N_{\rm at}$ two-level systems with Pauli operators
$\hat{\boldsymbol{\sigma}}_i=(\hat{\sigma}_i^x,\hat{\sigma}_i^y,
  \hat{\sigma}_i^z)$, $i = 1, \ldots, N_{\rm at}$, and set $\hbar=1$. The Hamiltonian consists of a
static native part and a periodic local control,
\begin{equation}
  \hat H(t)=\hat H_0+\hat H_c(t),\qquad
  \hat H_c(t)=\frac12\sum_i f_i(t)
  \mathbf n_i\cdot\hat{\boldsymbol{\sigma}}_i,
  \label{eq:H-general}
\end{equation}
where $f_i(t+T)=f_i(t)$ and $\mathbf n_i$ is a fixed unit vector
specifying the control axis at site $i$. The native part is a generic
two-body spin Hamiltonian,
\begin{equation}
  \hat H_0=\sum_{i<j}\sum_{\mu\nu}J^{\mu\nu}_{ij}\,
  \hat\sigma_i^{\mu}\hat\sigma_j^{\nu}
  +\sum_i\mathbf h_i\cdot\hat{\boldsymbol{\sigma}}_i,
  \label{eq:H0-generic}
\end{equation}
with couplings $J^{\mu\nu}_{ij}$ fixed by the platform and local fields
$\mathbf h_i$. Nothing in this section depends on the form of the
couplings; the tools introduced here apply to any Hamiltonian of this
type. In Sec.~\ref{sec:ising} we are going to specialize the results for Rydberg atom arrays.

\subsection{Toggling frame and average Hamiltonian}
\label{sec:toggling}

The rotation angle, or phase, of a single spin $i$ generated by the control $f_i(t)$ can be written as
\begin{equation}
  \theta_i(t)=\int_0^t f_i(t')\,dt',
\end{equation}
and the corresponding control propagator reads
\begin{equation}
  \hat U_c(t)=
  \exp\left[-\frac i2\sum_i\theta_i(t)\;
  \mathbf n_i\cdot\hat{\boldsymbol{\sigma}}_i\right].
  \label{eq:Uc}
\end{equation}
The usual way to describe the system under such a control is to work in
the interaction frame that rotates together with the control:
\begin{equation}
  \widetilde{\hat{H}}(t)=\hat U_c^\dagger(t)\hat H_0\hat U_c(t).
  \label{eq:H-toggling}
\end{equation}
Let us observe that the rotation acts on each spin
separately. Decomposing $\hat{\boldsymbol{\sigma}}_i$ into its component
along the control axis, $\hat\sigma_i^{\parallel}=\mathbf n_i\cdot
  \hat{\boldsymbol{\sigma}}_i$, and its transverse part
$\hat{\boldsymbol{\sigma}}_i^{\perp}$, we observe that the longitudinal component is invariant while the transverse part rotates in the plane perpendicular to $\mathbf n_i$,
\begin{align}
  &\hat U_c^\dagger(t)\,\hat{\boldsymbol{\sigma}}_i^{\perp}\,\hat U_c(t)
  =\cos\theta_i(t)\,\hat{\boldsymbol{\sigma}}_i^{\perp}
  +\sin\theta_i(t)\,\bigl(\mathbf n_i\times\hat{\boldsymbol{\sigma}}_i\bigr), \notag \\
&\hat U_c^\dagger(t)\,\hat{\boldsymbol{\sigma}}_i^{\parallel}\,\hat U_c(t) = \hat{\boldsymbol{\sigma}}_i^{\parallel}.
  \label{eq:rotation-generic}
\end{align}

Every term of $\hat H_0$ is a product of the terms in Eq.~\eqref{eq:rotation-generic}, hence $\widetilde{\hat{H}}(t)$ is equal to $\hat H_0$ with every transverse operator dressed by a cosine or a sine of the accumulated angle of its site.

We impose the cyclicity condition, i.e.\ all the spins perform an
integer number of complete rotations within one period $T$,
\begin{equation}
  \theta_i(T)\in2\pi\mathbb Z\qquad\forall i,
  \label{eq:cyclicity}
\end{equation}
so that $\hat U_c(T)=\eta\mathbb I$, with $\eta=\pm1$ a global phase.
Consequently, after one complete period, the control itself leaves no
residual spin rotation, and the net evolution can be described by an
effective, time-independent Floquet Hamiltonian~\cite{BukovPolkovnikovReview,EckardtRMP}:
\begin{equation}
  \hat U(T)=\eta \, e^{-i\hat H_FT}.
\end{equation}
The latter obeys a perturbative expansion (Floquet–Magnus expansion)
\begin{equation}
  \hat H_F=\hat H^{(0)}+\hat H^{(1)}+\cdots
\end{equation}
that, at leading order, consists in replacing the time-dependent Hamiltonian by its average over a cycle (average Hamiltonian theory)~\cite{HaeberlenWaughAHT,KuwaharaMoriSaito},
\begin{equation}
  \hat H^{(0)}=\frac1T\int_0^T\widetilde{\hat{H}}(t)\,dt.
  \label{eq:AHT}
\end{equation}
The higher-order terms account for the non-commutativity of the
toggling-frame Hamiltonian at different times; the conditions under
which these corrections are small are discussed in
Sec.~\ref{sec:validity}.

\subsection{Phase overlaps}
\label{sec:overlaps}

Engineering a target Hamiltonian reduces to computing the period averages of
$\cos\theta_i(t)$ and $\sin\theta_i(t)$ and their products, which determine how strongly the
control preserves or suppresses each interaction. Denoting the average over one period by
$\mean{\,\cdot\,}=\frac1T\int_0^T(\cdot)\,dt$, we define, for each pair of
sites, the overlaps of the phase difference and of the phase sum,
\begin{equation}
  c^{\pm}_{ij}=\mean{\cos(\theta_i\pm\theta_j)},\qquad
  s^{\pm}_{ij}=\mean{\sin(\theta_i\pm\theta_j)},
  \label{eq:overlap}
\end{equation}
and, for each site, the single-site averages
\begin{equation}
  \bar c_i=\mean{\cos\theta_i},\qquad
  \bar s_i=\mean{\sin\theta_i}.
  \label{eq:overlap-site}
\end{equation}
A product of two longitudinal components in $\hat H_0$ is
unchanged. A product of a longitudinal and a transverse component carries
a single cosine or sine, and averages to the single-site quantities (Eq.~\eqref{eq:overlap-site}). A product of two transverse components carries
a product of two cosines or sines, which the product formulas reduce to (Eq.~\eqref{eq:overlap}),
\begin{align}
  \mean{\cos\theta_i\cos\theta_j}&=\tfrac12\bigl(c^+_{ij}+c^-_{ij}\bigr),\notag\\
  \mean{\sin\theta_i\sin\theta_j}&=\tfrac12\bigl(c^-_{ij}-c^+_{ij}\bigr),\notag\\
  \mean{\cos\theta_i\sin\theta_j}&=\tfrac12\bigl(s^+_{ij}-s^-_{ij}\bigr),\notag\\
  \mean{\sin\theta_i\cos\theta_j}&=\tfrac12\bigl(s^+_{ij}+s^-_{ij}\bigr).
  \label{eq:dictionary}
\end{align}
Being averages of cosines and
sines, all these quantities lie between $-1$ and $1$: the control can
modify the weight of a bond but it cannot exceed the native couplings. The final engineered Hamiltonian depends on the orientation of the native
operators with respect to the control axes and on the choice of the particular control.

\subsection{Piecewise-constant controls}
\label{sec:piecewise}

The overlaps \eqref{eq:overlap} and \eqref{eq:overlap-site} are defined
for any periodic drive. We now restrict to piecewise-constant
controls. We divide the control period
into windows indexed by $\mu$, each starting at time $t_\mu$ and of
duration $p_\mu T$, with $\sum_\mu p_\mu=1$. In window $\mu$ the drive
amplitude on site $i$ takes the constant value $f_{i\mu}$, so that the
phase evolves linearly,
\begin{equation}
  \theta_i(t)=\theta_i(t_\mu)+f_{i\mu}\,(t-t_\mu).
  \label{eq:linear-phase}
\end{equation}
The pair overlaps are the real and imaginary parts of the phase factor averaged over a period, which splits into a sum over windows,
\begin{equation}
  c^\pm_{ij}+i\,s^\pm_{ij}
  =\sum_\mu p_\mu\,\mean{e^{i[\theta_i(t)\pm\theta_j(t)]}}_\mu,
  \label{eq:window-sum}
\end{equation}
where $\mean{f}_\mu=\frac{1}{p_\mu T}\int_{t_\mu}^{t_\mu+p_\mu T}f(t)\,dt$ is the average over window $\mu$.

A phase combination $\theta_i\pm\theta_j$ is \emph{locked} in window $\mu$
when $f_{i\mu}\pm f_{j\mu}=0$, so that it keeps its initial value and its
phase factor survives the window average,
\begin{equation}
  \mean{e^{i[\theta_i(t)\pm\theta_j(t)]}}_\mu
  = e^{i[\theta_i(t_\mu)\pm\theta_j(t_\mu)]}.
\end{equation}
It is \emph{winding} when
$(f_{i\mu}\pm f_{j\mu})\,p_\mu T=2\pi n$ with $n$ a nonzero integer, so
that its phase factor completes $n$ full turns and the average vanishes,
\begin{equation}
  \mean{e^{i[\theta_i(t)\pm\theta_j(t)]}}_\mu = 0.
\end{equation}

Suppose the phase difference between sites $i$ and $j$ is locked in
the windows belonging to a set $L_{ij}$ and winds in all other
windows. If the locked phase differences are multiples of $2\pi$, then
\begin{equation}
  c^-_{ij}=w_{ij},\qquad s^-_{ij}=0,\qquad
  w_{ij}=\sum_{\mu\in L_{ij}}p_\mu.
  \label{eq:weight}
\end{equation}
The weight $w_{ij}$ is therefore the fraction of the period during
which the two sites rotate at the same rate. Requiring the phase sum
to wind in every window gives $c^+_{ij}=s^+_{ij}=0$; winding each
individual phase in every window gives $\bar c_i=\bar s_i=0$.

The effective interaction graph is thus fixed by the locking pattern:
bonds within a sub-ensemble retain their full weight, while bonds between
sub-ensembles are reduced to $w_{ij}$. Additional windows allow more
general weights, at the cost of further integer constraints
(Appendix~\ref{app:windows}).
Hamiltonian engineering thereby becomes an inverse problem: given target
bond weights $w_{ij}$, find windows and drive amplitudes that realize
$c^-_{ij}=w_{ij}$ on every bond while the remaining overlaps vanish. For
arbitrary waveforms this is a continuous optimization over the functions
$f_i(t)$; for piecewise-constant controls it reduces to choosing a locking
pattern subject to integer winding conditions. We now work this out for the Rydberg Ising-like Hamiltonian.

\section{The Rydberg Ising Hamiltonian}
\label{sec:ising}

\subsection{Ising interaction under Rabi control}
\label{sec:rydberg}

Let us consider a neutral atom platform described by an Ising-like Hamiltonian~\cite{BrowaeysLahayeReview,HenrietQuantum2020,SchollNature2021}. There, the native interaction of a system of Rydberg
atoms can be written as
$\sum_{i<j}J_{ij}\hat n_i\hat n_j-\sum_i\delta_i\hat n_i$, where
$\hat n_i=(1+\hat\sigma_i^z)/2$ and $J_{ij}=C_6/r_{ij}^6$. Here, $C_6$ is a constant determined by the atom and Rydberg level exploited, while $r_{ij}$ is the atoms pairwise distance. Up to an additive constant, this
becomes
\begin{equation}
  \hat H_{ZZ}=
  \sum_{i<j}\frac{J_{ij}}4\hat\sigma_i^z\hat\sigma_j^z
  -\sum_i\frac{h_i}{2}\hat\sigma_i^z,
  \label{eq:H-ising}
\end{equation}
with
\begin{equation}
  h_i=\delta_i+\Delta_i,\qquad
  \Delta_i=-\frac12\sum_{j\ne i}J_{ij}.
  \label{eq:residual-field}
\end{equation}
In the language of Eq.~\eqref{eq:H0-generic}, the only non-zero
couplings are $J^{zz}_{ij}=J_{ij}/4$ and the fields are longitudinal,
$\mathbf h_i=-(h_i/2)\hat{\mathbf z}$. The residual field vanishes for
the static choice $\delta_i=-\Delta_i=\frac12\sum_{j\ne i}J_{ij}$. The
control is the local Rabi frequency, $f_i=\Omega_i(t)$, which rotates
every spin about the common axis $\mathbf n_i=\hat{\mathbf x}$.

Every operator of $\hat H_{ZZ}$ is a $\hat\sigma^z$, transverse to the
control axis, so Eq.~\eqref{eq:rotation-generic} applies to every term giving:
\begin{equation}
  \begin{aligned}
    \widetilde{\hat\sigma}_i^z
    &=\cos\theta_i\,\hat\sigma_i^z+
    \sin\theta_i\,\hat\sigma_i^y,\\
    \widetilde{\hat\sigma}_i^y
    &=\cos\theta_i\,\hat\sigma_i^y-
    \sin\theta_i\,\hat\sigma_i^z,\\
    \widetilde{\hat\sigma}_i^x
    &=\hat\sigma_i^x.
  \end{aligned}
  \label{eq:rotated}
\end{equation}
Using these rotations in Eq.~\eqref{eq:AHT}, the zero-th order of the perturbative expansion can be expressed as
\begin{align}
  \hat H_{ZZ}^{(0)}
  ={}&\sum_{i<j}\frac{J_{ij}}4
  \bigl[
    \mean{\cos\theta_i\cos\theta_j}\hat\sigma_i^z\hat\sigma_j^z+
    \mean{\sin\theta_i\sin\theta_j}\hat\sigma_i^y\hat\sigma_j^y \notag\\
    &\qquad+
    \mean{\cos\theta_i\sin\theta_j}\hat\sigma_i^z\hat\sigma_j^y+
    \mean{\sin\theta_i\cos\theta_j}\hat\sigma_i^y\hat\sigma_j^z
  \bigr]\notag\\
  &-\sum_i\frac{h_i}{2}
  \left(\bar c_i\,\hat\sigma_i^z+\bar s_i\,\hat\sigma_i^y\right).
  \label{eq:H0-ising}
\end{align}
Thus, the cosine overlaps determine the diagonal spin
couplings, the sine overlaps generate mixed $yz$ interactions, and the
single-site averages set the residual local field. When the sine
overlaps vanish and $c^+_{ij}=0$, the Ising bond reduces to
\begin{equation}
  \hat H_{ZZ}^{(0)}
  =\sum_{i<j}\frac{J_{ij}}8c^-_{ij}
  \left(\hat\sigma_i^z\hat\sigma_j^z+
  \hat\sigma_i^y\hat\sigma_j^y\right)
  -\sum_i\frac{h_i}{2}\bar c_i\,\hat\sigma_i^z,
  \label{eq:flip-flop}
\end{equation}
whose weight is set by $c^-_{ij}$ alone.
Therefore, with piecewise-constant controls, Eq.~\eqref{eq:weight} sets
$c^-_{ij}=w_{ij}$ and removes the sine, sum and single-site overlaps, so
that Eq.~\eqref{eq:flip-flop} becomes the native Ising graph reweighted bond by bond ($J_{ij}\to w_{ij}J_{ij}$) and turned into a flip-flop
interaction in the $yz$ plane. The simplest protocol of this kind, two
windows on a bipartite lattice, is derived in the next subsection.

\subsection{Two-window protocol on a bipartite lattice}
\label{sec:twowindow}

\begin{figure*}[t]
  \centering
  \includegraphics[width=\textwidth]{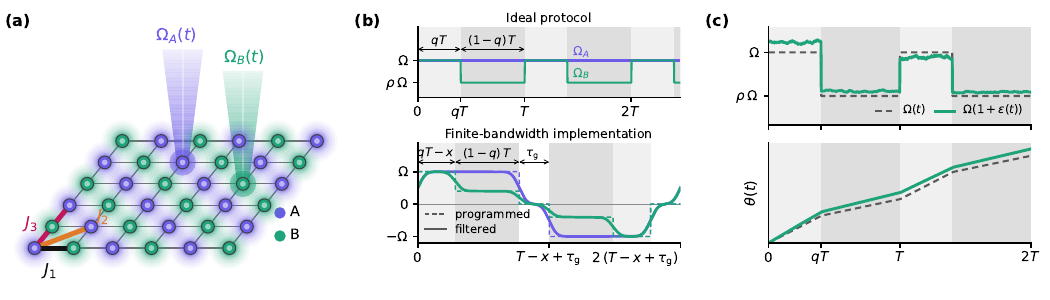}
  \caption{The two-window protocol and its control imperfections.
    (a)~Square lattice with sublattices $A$ and $B$, addressed by
    independent Rabi drives $\Omega_A(t)$ and $\Omega_B(t)$; $J_1$, $J_2$,
    and $J_3$ mark the native couplings of the first three neighbour shells.
    (b)~Drives over two periods. Top: ideal protocol, with both sublattices
    at $\Omega$ during the first window (light shading) and $B$ at
    $\rho\Omega$ during the second (dark shading).
    Bottom: Improved protocol which removes odd-order terms in the Magnus expansion by alternating the sign of the drive between periods, and taking into account the effect of modulation with a finite bandwidth. The second period runs in reverse order, each period ends with a dark gap $\tau_{\rm g}$, and the first window is shortened by $x$. Dashed lines show the programmed waveform, solid lines the filtered one.
    (c)~Amplitude noise on sublattice $B$. Top: nominal (dashed) and
    realized (solid) Rabi frequency. Bottom: the corresponding accumulated
    phase $\theta(t)$, which drifts away from its nominal value.}
  \label{fig:cartoon}
\end{figure*}

Consider a bipartite lattice with sublattices $A$ and $B$ as in Fig.~\ref{fig:cartoon}(a). We divide
each control period into two windows, of durations $qT$ and $(1-q)T$,
where $0<q<1$. In the first window, both sublattices are driven at
$\Omega$. In the second, the drive on $A$ remains $\Omega$, while the
drive on $B$ is changed to $\rho\Omega$ (see Fig.~\ref{fig:cartoon}(b)).

During the first window, the phases on the two sublattices advance at the
same rate, so every phase difference is locked. During the second window,
phase differences remain locked within each sublattice. We choose
$\Omega$, $\rho$, and $q$ so that the phase difference across every
$A$-$B$ bond winds in the second window and every phase sum winds in
both, as specified by the conditions in Eq.~\eqref{eq:integer} below, yielding
\begin{equation}
\begin{aligned}
  c^-_{ij}=
  \begin{cases}
    1,&i,j\text{ on the same sublattice},\\
    q,&i,j\text{ on opposite sublattices},
  \end{cases}
\end{aligned}
  \label{eq:two-window-weights}
\end{equation}
together with $c^+_{ij}=s^{\pm}_{ij}=0$ for all $i,j$.
Thus, same sublattice bonds retain their full weight, whereas
opposite sublattice bonds are reduced to the fraction $q$ of the
period during which their phase difference is locked.

During the first window, a phase sum advances by
\begin{equation}
    \theta_A+\theta_B=2\Omega \cdot qT.
\end{equation}
During the second, the phase difference and phase sum on an $A$-$B$
bond instead advance by
\begin{equation}
    \theta_A\mp\theta_B=\Omega(1\mp\rho)\cdot(1-q)T.
\end{equation}
Requiring these advances to
be integer multiples of $2\pi$ gives
\begin{equation}
  \begin{aligned}
    2\Omega \cdot qT&=2\pi k_1,\\
    \Omega(1-\rho)\cdot(1-q)T&=2\pi a,\\
    \Omega(1+\rho)\cdot(1-q)T&=2\pi b,
  \end{aligned}
  \label{eq:integer}
\end{equation}
where $k_1,a,b$ are positive integers and $a\ne b$. These conditions also make the phase
sums on same-sublattice bonds
wind in the second window, by $2\pi(a+b)$ on $A$ and $2\pi(b-a)$ on $B$. Solving for the
protocol parameters yields
\begin{equation}
  \begin{gathered}
    \Omega T=\pi N,\qquad
    q=\frac{k_1}{N},\\
    \rho=\frac{b-a}{b+a},\qquad
    N=k_1+a+b.
  \end{gathered}
  \label{eq:J123-solution}
\end{equation}
A negative $\rho$ is implemented by shifting the phase of the drive on sublattice $B$ by $\pi$.

Over a complete period, the accumulated phases are
$\theta_A(T)=\pi N$ and $\theta_B(T)=\pi(N-2a)$. The cyclicity
condition in Eq.~\eqref{eq:cyclicity} is therefore satisfied on both
sublattices precisely when $N$ is even. To suppress the averaged
single-site fields dynamically, we additionally choose $k_1$ even.
Together, these conditions ensure that each single-site phase
winds by a nonzero integer multiple of $2\pi$ in both windows, giving
$\bar c_i=\bar s_i=0$ and no single-body term at leading order
(see Sec.~\ref{sec:validity} for details).
Alternatively, the fields can be cancelled statically by
setting $h_i=0$, which is the choice we make in the following.

\subsection{Frustrated \texorpdfstring{$J_1$-$J_2$-$J_3$}{J1-J2-J3} model on the square lattice}
\label{sec:square}
With the residual single-site fields removed as described above,
substituting the two-window overlaps into Eq.~\eqref{eq:flip-flop}
gives
\begin{equation}
  \hat H_{ZZ}^{(0)}
  =\sum_{i<j}K_{ij}
  \left(
    \hat\sigma_i^z\hat\sigma_j^z+
    \hat\sigma_i^y\hat\sigma_j^y
  \right),
  \qquad
  K_{ij}=\frac{w_{ij}J_{ij}}{8},
  \label{eq:J123-H0}
\end{equation}
with $w_{ij}=1$ on same-sublattice bonds and $w_{ij}=q$ on
opposite-sublattice bonds.

On a square lattice, nearest-neighbour bonds connect opposite
sublattices, whereas second- and third-neighbour bonds connect sites on
the same sublattice, so that $K_1=qJ_1/8$ while $K_{2,3}=J_{2,3}/8$. For
native van der Waals interactions, $J_{ij}\propto r_{ij}^{-6}$, the
geometry fixes $J_2/J_1=1/8$ and $J_3/J_1=1/64$, hence
\begin{equation}
  \frac{K_2}{K_1}=\frac{1}{8q},\qquad
  \frac{K_3}{K_2}=\frac18.
  \label{eq:J123-ratios}
\end{equation}
The frustration ratio is thus set directly by the window durations.
Further shells follow the same rule and remain weak:
$K_4/K_1=1/125$ and $K_5/K_1=1/(512q)$.

For the classical $J_1$-$J_2$ model, the Néel and stripe states are
degenerate at $K_2/K_1=1/2$, reached at $q=1/4$. Including $K_3$, the
Néel state becomes unstable when $K_2+2K_3>K_1/2$~\cite{MoreoPRB1990}, that is, for
$K_2/K_1>2/5$ or $q<5/16$. Both sides of the Néel instability are thus
accessible with small winding numbers.

\section{Validity and hardware noise}
\label{sec:hardware}
In this section we establish the regime in which the effective description
of Sec.~\ref{sec:ising} is valid and assess its three main hardware
imperfections: the finite bandwidth of the controls, the positional
disorder of the atoms, and the amplitude noise of the drives.

\subsection{Validity and operating point}
\label{sec:validity}

The effective Hamiltonians derived above retain only the zeroth-order term of the Floquet-Magnus expansion.
Under the cyclicity condition of Eq.~\eqref{eq:cyclicity}, the stroboscopic evolution is generated by the Floquet Hamiltonian $\hat H_F = \sum_n \hat H^{(n)}$ of the toggling frame, whose first two terms are
\begin{align}
  \hat{H}^{(0)} &= \mean{\widetilde{\hat{H}}}, \notag \\
  \hat{H}^{(1)} &= -\frac{i}{2T} \int_0^T dt_1 \int_0^{t_1} dt_2\,
  \comm{\widetilde{\hat{H}}(t_1)}{\widetilde{\hat{H}}(t_2)}.
  \label{eq:magnus1}
\end{align}
The zeroth order is the period average used so far, and the first order accounts for the non-commutativity of the toggling-frame Hamiltonian at different times.

Truncating the expansion at $\hat H^{(0)}$ requires $\norm{\hat H^{(1)}} \ll \norm{\hat H^{(0)}}$ in the operator norm.
Both norms grow with the size of the register, so we compare them through the local energy scale $\lambda$, the largest total norm of the terms of $\hat H_0$ that act on one site.
For the Ising Hamiltonian it reads
\begin{equation}
  \lambda = \max_i \left( \sum_{j \neq i} \frac{\abs{J_{ij}}}{4}
  + \frac{\abs{h_i}}{2} \right).
  \label{eq:local-scale}
\end{equation}
The rotation of Eq.~\eqref{eq:Uc} preserves the norm and the support of each term, and two terms commute unless they share a site, so that
\begin{equation}
  \norm{\comm{\widetilde{\hat{H}}(t_1)}{\widetilde{\hat{H}}(t_2)}} \le 2 N_{\rm at} \lambda^2,
  \qquad
  \norm{\hat{H}^{(1)}} \le \frac{N_{\rm at} \lambda^2 T}{2}.
\end{equation}

This bound must be compared with the norm of the engineered Hamiltonian, which we express through the same local scale.
For $h_i = 0$, the triangle inequality gives $\norm{\hat H_0} \le N_{\rm at} \lambda / 2$, and we write:
\begin{equation}
  \norm{\hat H_0} = \kappa \, \frac{N_{\rm at} \lambda}{2},
  \qquad
  \kappa \le 1 .
  \label{eq:kappa}
\end{equation}
The upper bound $N_{\rm at} \lambda / 2$ is reached only if all the sites are as strongly coupled as the most coupled one (for example, with periodic boundary conditions), and for a state that gives every term its largest energy.
The factor $\kappa$ is the fraction of this value that the actual register reaches.
It falls below one when some sites are less coupled, such as the boundary sites, which have fewer neighbours, and when no state maximizes all the terms at once, for instance because they do not commute.
For $J_{ij} > 0$ only the first reason applies: the norm is reached on the polarized state, and $\kappa$ is the average of $\sum_{j \neq i} J_{ij}$ over the sites divided by its maximum.

We define $\lambda^{(0)} \le \lambda$ and $\kappa^{(0)}$ in the same way for $\hat H^{(0)}$, where a bond $K_{ij} (\hat\sigma^z_i \hat\sigma^z_j + \hat\sigma^y_i \hat\sigma^y_j)$ has norm $2 \abs{K_{ij}}$.
Then
\begin{equation}
  \frac{\norm{\hat{H}^{(1)}}}{\norm{\hat{H}^{(0)}}} \le \lambda T\,
  \frac{\lambda}{\kappa^{(0)} \lambda^{(0)}} ,
  \qquad
  \lambda T \ll \kappa^{(0)}\, \frac{\lambda^{(0)}}{\lambda} ,
  \label{eq:validity}
\end{equation}
where the second relation is the condition for neglecting $\hat H^{(1)}$.
It is stricter than the usual high-frequency criterion $\lambda T \ll 1$: the bound on $\hat H^{(1)}$ does not shrink with the engineered weights while $\hat H^{(0)}$ does, so the more strongly a coupling is suppressed, the more sensitive it is to the first-order correction.
Since $\kappa^{(0)}$ appears in the denominator, the condition requires a lower bound on it.
For the target of Eq.~\eqref{eq:J123-H0} all $K_{ij} > 0$, and the state with all spins along $z$ has the energy $\sum_{i<j} K_{ij}$, so that
\begin{equation}
  \kappa^{(0)} \ge \frac{1}{2 N_{\rm at}} \sum_i \frac{\bar K_i}{\max_k \bar K_k} ,
  \qquad
  \bar K_i = \sum_{j \neq i} K_{ij} .
\end{equation}
This bound tends to $1/2$ for a large register.
A bond reaches its largest energy $2 K_{ij}$ only in an entangled state of its two sites, which a site cannot form with all of its neighbours at once.

For Rabi control of the Ising register with $h_i = 0$, in terms of $r = \Omega / J_1$ and $\gamma = \max_i \sum_{j \neq i} \abs{J_{ij}} / (4 J_1)$,
\begin{equation}
  \lambda T = \gamma \frac{\Omega T}{r} = \frac{\gamma \pi N}{r},
  \label{eq:epsT-rabi}
\end{equation}
with $\gamma \simeq 1.16$ in the bulk of a square lattice for $J_{ij} \propto r_{ij}^{-6}$.
The operating point is thus set by three parameters: $r$ separates the drive from the interactions, $N$ fixes the period and the accessible weights $q = k_1 / N$, and $q$ sets the sensitivity to the first-order correction through $\lambda^{(0)}$.
A finer grid of weights requires a larger $N$, while a smaller $q$ requires a larger $r$.

The condition~\eqref{eq:validity} is sufficient, not necessary: the bound adds the norms of all the commutators and ignores their cancellations.
For the emulations of Sec.~\ref{sec:numerics}, $r = 15.9$ and $N = 8$ give $\lambda T \simeq 1.8$, while the right-hand side of Eq.~\eqref{eq:validity} is at most $0.34$ for $q = 1/4$ and $0.56$ for $q = 1/2$, so the condition is not met.
The bound is nevertheless pessimistic: the error measured in Sec.~\ref{sec:validity-numerics} at this operating point is smaller than the bound suggests, in particular for the symmetrized protocol introduced below.
The bound therefore gives the scaling of the error with $r$, $N$ and $q$, and its prefactor is obtained numerically.

The leading correction can be removed by symmetry.
A $\pi$ jump of the drive between consecutive periods sends $\Omega_i \to -\Omega_i$ on every site, which leaves $\hat H^{(0)}$ unchanged and reverses $\hat H^{(1)}$ which is odd in the drive, so that it cancels over two periods, at no cost for ideal switching (see Sec.~\ref{sec:bandwidth}).
In that case, the protocol is not periodic anymore: this can be fixed by playing the windows of every second period in reverse order (window 1, window 2, window 2, window 1). The toggling-frame Hamiltonian is then symmetric over the block of duration $2T$, $\widetilde{\hat{H}}(2T - t) = \widetilde{\hat{H}}(t)$.
The first-order correction vanishes~\cite{Mansfield1971,TylerPRA2023}, as does every odd Magnus order~\cite{ChoiPRX2020,Wang1972}, and the leading residual scales as $1/r^2$ instead of $1/r$.
The winding conditions are unchanged, because every period is the original one.
We refer to this combination as the symmetrized protocol; both scalings are verified numerically in Sec.~\ref{sec:validity-numerics}.

Equation~\eqref{eq:local-scale} also shows why we cancel the residual field statically.
Without compensation, $\delta_i = 0$, the field term has the norm $\abs{h_i}/2 = \sum_{j \neq i} \abs{J_{ij}}/4$, equal to that of the interactions of its site, and $\lambda$ doubles.
The dynamical cancellation $\bar c_i = \bar s_i = 0$ removes the field from $\hat H^{(0)}$ only: $\lambda^{(0)}$ is unchanged, and the bound of Eq.~\eqref{eq:validity} grows by a factor of four.
At higher orders the field generates single-site terms.
For a site driven at constant $\Omega$, the field alone gives
\begin{equation}
  \hat H_{F,i} = \frac{h_i^2}{4 \Omega} \hat\sigma^x_i - \frac{h_i^3}{4 \Omega^2} \hat\sigma^z_i + \dots,
\end{equation}
and the second term, of even order, survives the symmetrized protocol.
For $h_i = 0$, instead, the global flip $\prod_i \hat\sigma^x_i$ commutes with the drive and with $\hat H_0$, and no longitudinal single-site term appears at any order.
A global detuning matched to the bulk already restores $\lambda = \gamma J_1$, since on a boundary site the residual field exactly makes up for the missing couplings, $\sum_{j \neq i} \abs{J_{ij}}/4 + \abs{h_i}/2 = \gamma J_1$.
It leaves, however, the boundary fields in $\hat H^{(0)}$ whenever the single-site averages do not vanish, as for the filtered pulses of Sec.~\ref{sec:bandwidth}.

\subsection{Finite bandwidth}
\label{sec:bandwidth}

The ideal window protocol assumes instantaneous switching of the
controls. A modulator with bandwidth $\nu$ instead produces filtered
drives
\begin{equation}
  \Omega'_i(t)=
  \int_{-\infty}^{\infty}g(t-t')\,\Omega_i(t')\,dt',
  \label{eq:filtered-drive}
\end{equation}
where $g$ is a normalized response kernel of width of order $1/\nu$. The
filter preserves the area of a periodic waveform over a period, so the
net rotation remains cyclic, but it smoothens the transitions and thereby shifts the relative phase between sublattices at the boundaries of the windows. This effect is small as long as the windows periods $T$ are long compared with $1/\nu$.

The main problem of a finite bandwidth lies in the sign reversal of the drive introduced in Sec.~\ref{sec:validity}: on current devices the drive is switched
off for a time $\tau_g\sim 1/\nu$, so called dark gap [Fig.~\ref{fig:cartoon}(b)], before it is reversed~\cite{WurtzAquila2023,PulserQuantum2022,PulserDocs}, so that every period must end with a dark gap of
duration $\tau_{\rm g}$ and the period becomes $T+\tau_{\rm g}$. During the dark gap all site phases $\theta_i$ are frozen, and every phase combination is locked at a multiple of $2\pi$. In the assumption of infinite bandwidth the edges of the pulse can be assumed sharp, the average over the block of two periods leaves $c^-_{ij}=1$ on same-sublattice bonds and gives
\begin{equation}
  c_{AB}^-=\frac{qT+\tau_{\rm g}}{T+\tau_{\rm g}},\qquad
  c_{ij}^+=\frac{\tau_{\rm g}}{T+\tau_{\rm g}},
  \label{eq:gap-overlaps}
\end{equation}
for $i,j$ on every bond. A nonzero $c^+_{ij}$, here of order
$\tau_{\rm g}/T\sim\Omega/(\pi N\nu)$, unbalances the two components of
the flip-flop interaction (see Eq.~\eqref{eq:J123-H0}) and thus restores part of the native Ising interaction.

This difference can be cancelled by shortening the first window by a time $x$. Every phase sum advances at the rate $2\Omega$ during that window, so it now stops $2\Omega x$ short of a full turn. Two things change in the average over the block of two periods: the shortened windows no longer average to zero, and the gap that follows the first period is frozen at the phase $-2\Omega x$ instead of zero. Adding the two
contributions gives
\begin{equation}
  c_{ij}^++i\,s_{ij}^+
  =\frac{e^{-i\Omega x}}{T-x+\tau_{\rm g}}
  \Bigl[\tau_{\rm g}\cos(\Omega x)-\frac{\sin(\Omega x)}{\Omega}\Bigr],
  \label{eq:cut-overlap}
\end{equation}
where the first term comes from the gaps and the second from the
shortened windows. Both overlaps therefore vanish on every bond when the condition
\begin{equation}
  \tan(\Omega x)=\Omega\tau_{\rm g},
  \label{eq:cut}
\end{equation}
is satisfied. Thus, the rescaling of opposite-sublattice bonds becomes
\begin{equation}
  q_{\rm eff}=\frac{qT-x+\tau_{\rm g}}{T-x+\tau_{\rm g}}
  \label{eq:qeff}
\end{equation}
in place of $q$. Since $x<\tau_{\rm g}$, the correction always increases
the weight, $q_{\rm eff}>q$. The gaps and the cut also leave nonzero
single-site averages, so the residual field cannot be cancelled
dynamically and must be removed statically.

Equations~\eqref{eq:cut-overlap}--\eqref{eq:qeff} hold for sharp edges.
In practice, we evaluate the overlap integrals on the filtered waveform with finite bandwith $\nu$ and choose $x$ to minimize $\max_{ij}[(c_{ij}^+)^2+(s_{ij}^+)^2]$: $q_{\rm eff}$ is then the resulting $c_{AB}^-$.

\subsection{Position noise}
\label{sec:position-noise}

The atomic positions, $\mathbf r_i=\mathbf r_i^0+\delta\mathbf r_i$,
fluctuate from shot to shot and are approximately frozen during a
run~\cite{dalyac2026noiseawareemulationcrossdevicevalidation}. Since the
control phases do not depend on the positions, the overlap weights are
unchanged, and the protocol inherits the positional disorder of the
native couplings without suppressing it. For a power-law interaction
$J_{ij}\propto r_{ij}^{-\alpha}$, to first order,
\begin{equation}
  \frac{\delta K_{ij}}{K_{ij}}
  =\frac{\delta J_{ij}}{J_{ij}}
  =-\alpha\frac{\delta r_{ij}}{r_{ij}},
  \qquad
  \delta r_{ij}=
  \hat{\mathbf r}_{ij}\cdot
  (\delta\mathbf r_i-\delta\mathbf r_j),
  \label{eq:position-noise}
\end{equation}
with $\alpha=6$ for van der Waals and $\alpha=3$ for dipolar
interactions. Independent displacements of root-mean-square amplitude
$\sigma_r$ per axis give a relative coupling spread
$\sqrt{2}\alpha\sigma_r/r_{ij}$.

The residual field of the Ising register is a sum over bonds and
fluctuates by $\delta\Delta_i=-\frac12\sum_{j\ne i}\delta J_{ij}$. On a
symmetric lattice, the displacement of site $i$ itself cancels to first
order between opposite bonds, and the nearest neighbours give
$\sigma_\Delta\simeq\alpha\sigma_rJ_1/a$, with $a$ the lattice spacing,
which can be substantial relative to $K_1=qJ_1/8$ when $q$ is small.
Static detuning compensation removes only the mean field, whereas
dynamical cancellation, $\bar c_i=\bar s_i=0$, would remove the averaged
field whatever its value in a given shot, but is lost with the dark gaps of Sec.~\ref{sec:bandwidth}.

\subsection{Amplitude noise}
\label{sec:amplitude-noise}

Let us now consider the errors on the amplitude of the drives. The Rabi
frequency delivered to atom $i$ carries a relative error $\epsilon_i$,
which we assume to be constant during a
run~\cite{dalyac2026noiseawareemulationcrossdevicevalidation}:
\begin{equation}
\Omega_i(t)\to(1+\epsilon_i)\,\Omega_i(t).
\end{equation}
Three contributions enter $\epsilon_i$. The first one is the shot-to-shot
fluctuation of the laser intensity, with spread
$\sigma_\Omega/\Omega\simeq0.3\%$. The second one is the Gaussian profile
of the beam, of waist $w_\Omega$, which gives
$\epsilon_i\simeq-x_i^2/w_\Omega^2$ for an atom at distance $x_i$ from
the beam axis. The third one is a calibration bias of order $1\%$.
Fluctuations of the intensity during a run are instead
neglected~\cite{dalyac2026noiseawareemulationcrossdevicevalidation}.

Since the error is static, the phase accumulated by each spin is simply
rescaled [Fig.~\ref{fig:cartoon}(c)],
\begin{equation}
\theta_i(t)\to(1+\epsilon_i)\,\theta_i(t),
\end{equation}
and, consequently, the cyclicity condition in Eq.~\eqref{eq:cyclicity}
is no longer satisfied. Without the sign reversal of
Sec.~\ref{sec:validity}, the excess rotation would appear in the averaged
Hamiltonian as a transverse field,
\begin{equation}
  \delta\hat H_\Omega
  =\sum_{i}\frac{\epsilon_i \mean{\Omega_i}}{2}\,\hat\sigma_i^x.
  \label{eq:amp-field}
\end{equation}
Let us observe that this field is removed by the sign reversal, since
the excess rotation accumulated during one period is undone in the
following one~\cite{Solomon1959}. Therefore, to first order in $\epsilon_i$, the amplitude
error only affects the effective couplings. In particular, bonds
within the same sublattice retain their weight, whereas on a bond between
opposite sublattices the phase difference no longer completes an integer
number of turns in the second window. For $i$ on sublattice $A$ and $j$
on sublattice $B$, the weight of the bond becomes
\begin{equation}
  q\to q+(1-q)\,\frac{\epsilon_i-\rho\,\epsilon_j}{1-\rho}.
  \label{eq:amp-weight}
\end{equation}
In addition, every bond acquires an anisotropy between the $zz$ and $yy$
couplings, of order $\epsilon$, together with a
Dzyaloshinskii-Moriya-like term which, at this order, does not modify the
strength of the couplings.

Two limits are of particular interest. If the error is common to all the
atoms, $\epsilon_i=\epsilon$, Eq.~\eqref{eq:amp-weight} reduces to
$q\to q+(1-q)\,\epsilon$ and the anisotropy is equal to $\epsilon$ on
every bond.
If instead the errors on different sites are independent, with spread
$\sigma_\epsilon$, from Eq.~\eqref{eq:amp-weight} we obtain the relative
spread of the opposite-sublattice couplings,
\begin{equation}
  \frac{\sigma_{K_1}}{K_1}
  =\frac{1-q}{q}\,\frac{\sqrt{1+\rho^2}}{1-\rho}\,\sigma_\epsilon,
  \label{eq:amp-spread}
\end{equation}
For the parameters of Sec.~\ref{sec:numerics}, this is one order of magnitude below the spread due to position disorder.

\section{Numerical benchmarks}
\label{sec:numerics}

\begin{table}
  \begin{ruledtabular}
    \begin{tabular}{cccccc}
      $q$   & $k_1$ & $a$ & $b$ & $N$ & $\rho$ \\
      \hline
      $1$   & $8$   & --  & --  & $8$ & --     \\
      $1/2$ & $4$   & $1$ & $3$ & $8$ & $1/2$  \\
      $1/4$ & $2$   & $2$ & $4$ & $8$ & $1/3$  \\
    \end{tabular}
  \end{ruledtabular}
  \caption{Parameters of the two-window protocol in the simulations.}
  \label{tab:protocol}
\end{table}
We now test the effective description and the noise analysis of
Sec.~\ref{sec:hardware} by exact simulation of the driven dynamics on a
$4\times4$ square register with open boundaries, $J_{ij}\propto r_{ij}^{-6}$
in units of the lattice spacing, and the residual field removed,
$h_i=0$. The parameters for the positional and amplitude noise are the ones in Ref.~\cite{dalyac2026noiseawareemulationcrossdevicevalidation}. Times are measured in units of the engineered
nearest-neighbour coupling and reported as $K_1 t$; in Table~\ref{tab:protocol} we report the integer parameters of the protocol.

We first take the
piecewise-constant drives of Sec.~\ref{sec:twowindow} and compare the
propagator of the full time-dependent Hamiltonian of Eq.~\eqref{eq:H-general}
over $n$ periods with that of the engineered Hamiltonian of Eq.
\eqref{eq:J123-H0} over the stroboscopic times $t_n = nT$. We then emulate the
protocol with the filtered pulses of Sec.~\ref{sec:bandwidth}, without
and with noise, starting from the Néel state, and follow the staggered
magnetization, which the platform can measure.

\subsection{Validity of the effective description}
\label{sec:validity-numerics}
\begin{figure}
  \centering
  \includegraphics[width=\columnwidth]{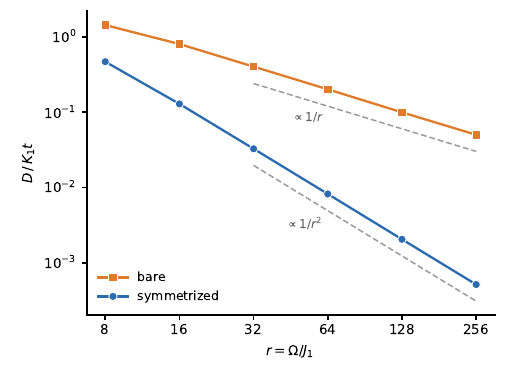}
  \caption{Error of the effective description for ideal drives on the
    $4\times4$ register at $q=1/4$: distance $D$ between the driven and
    the engineered propagators, per unit of engineered time $K_1$,
    against $r=\Omega/J_1$, evaluated at $K_1t_n\simeq0.5$. Dashed lines are $1/r$ and $1/r^2$.}
  \label{fig:magnus}
\end{figure}

\begin{figure*}
  \centering
  \includegraphics[width=\textwidth]{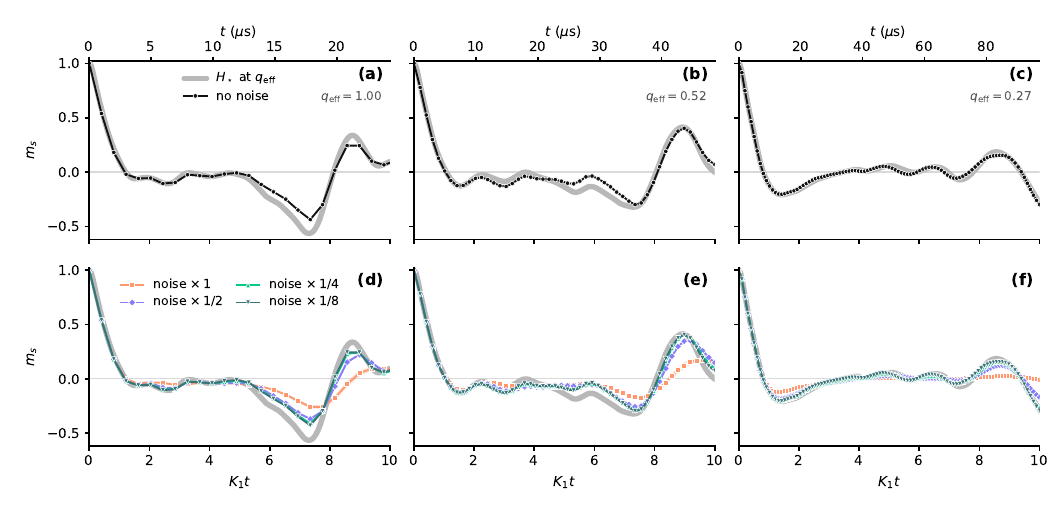}
  \caption{Staggered magnetization $m_s=\frac1{16}\sum_i(\pm1)^i\langle\hat\sigma^z_i\rangle$ of the $4\times4$ register from the Néel state, emulated with the filtered pulse of Fig.~\ref{fig:cartoon}(b) at $\nu=\SI{40}{MHz}$, for $q=1$, $1/2$ and $1/4$ from left to right.
    (a)--(c) Without noise, at the stroboscopic times $t_n$ (markers), against the engineered Hamiltonian at the delivered weight $q_{\rm eff}$ (thick line).
    (d)--(f) With amplitude and position noise, averaged over 50 shots: a static relative error on the Rabi frequency of each atom, of spread $\simeq0.3\%$, and frozen displacements of spread $\SI{0.22}{\micro\metre}$ in the plane and $\SI{1.0}{\micro\metre}$ out of it, at the nominal values and at fractions $1/2$, $1/4$ and $1/8$ of them; bands are the standard error. Here $\Omega/2\pi=\SI{8.33}{MHz}$ and $r=15.9$; the top axes give the time in microseconds.}
  \label{fig:dynamics}
\end{figure*}
Figure~\ref{fig:magnus} compares the propagator $\hat U(t_n)$ of the driven register with that of the engineered Hamiltonian, $\hat U_\star(t_n) = e^{-i \hat H^{(0)} t_n}$, through
\begin{equation}
  D = \min_\varphi \norm{\bigl( \hat U(t_n) - e^{i\varphi} \hat U_\star(t_n) \bigr) \ket{\psi}}
\end{equation}
on a random state $\ket{\psi}$, which estimates their normalized Frobenius distance.
The bare protocol follows $1/r$ and the symmetrized protocol $1/r^2$, as predicted in Sec.~\ref{sec:validity}.

Figure~\ref{fig:dynamics}(a)--(c) shows the corresponding emulation
with the pulse of Sec.~\ref{sec:bandwidth} which is the symmetrized protocol with
its adapted waveform with bandwidth $\nu=\SI{40}{MHz}$. The
register starts in the Néel state, and we show its staggered magnetization $m_s$. The reference is the engineered Hamiltonian at $q_{\rm eff}$,
which is $0.52$ and $0.27$ for $q=1/2$ and $1/4$. The emulation follows
it up to $K_1t=10$ for the three values of $q=1,1/2,1/4$, with a deviation of
$m_s$ of a few $10^{-2}$ on average and at most $0.13$.

Figure~\ref{fig:dynamics}(d)--(f) adds amplitude and position noise to
these emulations according to Ref.~\cite{dalyac2026noiseawareemulationcrossdevicevalidation}, at the nominal values given in the caption and at
fractions of them. At the nominal strength the
staggered magnetization is damped; at half of it the noiseless
curve is recovered for $q=1$ and $q=1/2$, and at a quarter for $q=1/4$.
The sensitivity grows as $q$ decreases. The relative disorder of the
couplings, Eq.~\eqref{eq:position-noise}, does not depend on $q$; what
grows is the residual field relative to $K_1$
(Sec.~\ref{sec:position-noise}) and the relative spread of the
opposite-sublattice weights under site-dependent amplitude errors,
proportional to $(1-q)/q$ (Sec.~\ref{sec:amplitude-noise}, Eq.~\eqref{eq:amp-spread}).

Since $K_1=qJ_1/8$, the engineered dynamics is slower than the original one: in
Fig.~\ref{fig:dynamics}, $K_1t=10$ takes about $25$, $50$ and
$\SI{100}{\micro\second}$ for $q=1$, $1/2$ and $1/4$. These times must
be compared with the lifetime and the dephasing time of the Rydberg
state~\cite{deLeseleucPRA2018}, $T_1\simeq\SI{100}{\micro\second}$ and
$T_2\simeq\SI{20}{\micro\second}$ on current devices~\cite{fang2025probing, sun2026observation,dalyac2026noiseawareemulationcrossdevicevalidation}, which the
emulations do not include. In cryogenic environment~\cite{dalyac2026noiseawareemulationcrossdevicevalidation} the lifetime is limited by black-body radiation and can reach about $\SI{230}{\micro\second}$ for Rydberg level $n=60$.

These times are set by the Rabi frequency and the $J_1/J_2$ ratio. If the drive, the couplings and the
modulation bandwidth are increased by the same factor, the curves of
Fig.~\ref{fig:dynamics}(a)--(c) do not change and only the time axis is
compressed. Such an increase is realistic. With state of the art laser power on the Rydberg transition,
a Rabi frequency $\Omega/2\pi\simeq\SI{20}{MHz}$ is expected at $n=75$ on
registers of about 200 atoms, with $T_1\simeq\SI{150}{\micro\second}$ and
$T_2\simeq\SI{400}{\micro\second}$.
Together with a bandwidth of $\SI{100}{MHz}$, $K_1t=10$ would then take $10$,
$20$ and $\SI{40}{\micro\second}$. Finally, we notice that the late revivals of Fig.~\ref{fig:dynamics} are a finite-size effect of the
$4\times4$ register, which a single decay or dephasing event suppresses, and are not expected on larger registers.

\section{Conclusions}
\label{sec:conclusion}

In this work we have shown that the periodic control of a small number
of sub-ensembles of qubits allows one to engineer effective spin
Hamiltonians in Rydberg atom arrays. The construction
applies to any two-body native Hamiltonian. In the toggling frame of the control,
every bond is reweighted by the period averages of trigonometric
functions of the phases accumulated by its two sites. In the
case of piecewise-constant drives, the choice of these weights reduces
to two ingredients: the choice of the windows in which the phase differences are locked and the integer conditions under which all the other phase combinations wind.

In particular, we have considered a Rydberg atom system described by an Ising-like Hamiltonian. In this case, a transverse Rabi control turns
the native couplings into a flip-flop exchange, whose inter-sublattice
weight is set by the duration of the locked window. This provides a
direct route to frustrated $J_1$-$J_2$-$J_3$ models on the square
lattice.

The accuracy that can be achieved is determined by the
separation between the timescales of the drive and of the interactions,
and the stability of the control waveforms.
The leading Floquet correction scales as the inverse of the
drive to coupling ratio $r$. It can be removed by reversing the sign of
the drive between consecutive periods and by ordering the windows
symmetrically in time, so that only a residual of order $1/r^2$ is left.
The drive amplitude error acts mainly through a staggered
transverse field, which is enhanced by a factor $r$ with respect to the
engineered couplings. For static errors, this field is canceled by the
same sign reversal. 
A finite bandwidth imposes dark gaps on the sign reversals, and these can be compensated by shortening the locked window.
Finally, the position
disorder is inherited from the native couplings.

The simulations of
Sec.~\ref{sec:numerics}, performed on a $4\times4$ register, confirm
the two scalings of the Floquet correction. In addition, they show the
effect of amplitude and position noise in the case of filtered pulses,
at the system size of current experiments. These results
support sub-ensemble control as an intermediate between
global driving and full site-resolved control.

Let us comment on the perspectives of this approach. The
engineered Hamiltonian is a frustrated quantum XY model in two
dimensions, for which quantum Monte Carlo is affected by the sign
problem~\cite{BeccaSorella2017} and tensor networks are limited to short times~\cite{Paeckel2019}. Since the number of controls does not grow with the register, the protocol is a natural candidate to explore regimes that are challenging for classical methods, by exploiting a neutral atom platform.
As already commented above, this would require large registers and evolution times of several $1/K_1$. Therefore, investigating the frustrated regime calls for a large Rabi frequency and interaction (at fixed ratio) and/or for long coherence times.
Finally, let us observe that the protocol can be extended to more sublattices and windows, at the cost of longer periods (as shown in Appendix~\ref{app:windows}); and that it would be interesting to study its practical implementation on Rydberg machines for other native interactions such as XY and XXZ Hamiltonians.

\begin{acknowledgments}

Pasqal acknowledges funding from the European Union under the project PASQuanS2.1
(HORIZON-CL4-2022-QUANTUM02-SGA, Grant Agreement 101113690).

Anthropic Opus 5.5 and Fable 5.2 were used during the preparation of this manuscript to assist with copyediting and text polishing, and to assist with portions of the analytical derivations and calculations presented in this work. All AI-assisted derivations and calculations were independently verified by the authors; all scientific claims, conclusions, and content of this manuscript remain the sole responsibility of the authors.
  
\end{acknowledgments}

\section*{Data availability}
The code and data that support the findings of this article will be made
publicly available in a later revision of this manuscript. In the meantime,
they are available from the authors upon reasonable request.

\bibliography{references}

\appendix

\section{Window protocols with more sublattices and windows}
\label{app:windows}

In this appendix we show that the two-window protocol of Sec.~\ref{sec:twowindow} is
only the simplest member of a larger family. We first derive the window average on which
the locking rules of Sec.~\ref{sec:piecewise} are based, and we then apply these rules
to lattices with three sublattices and to protocols with more than two windows.

\subsection{Window average}
Let us consider a phase combination $\phi=\theta_i\pm\theta_j$ in window $\mu$. Since
the drives are constant within the window, $\phi$ starts from the offset
$\psi_\mu=\phi(t_\mu)$ and grows linearly, advancing by
$\Theta_\mu=(f_{i\mu}\pm f_{j\mu})\,p_\mu T$. Its average over the window is therefore
\begin{equation}
  \mean{e^{i\phi}}_\mu
  =e^{i\psi_\mu}\,\frac{e^{i\Theta_\mu}-1}{i\Theta_\mu}.
  \label{eq:window-average}
\end{equation}
Two cases are of particular interest. If the combination is locked, $\Theta_\mu=0$, the
average is equal to $e^{i\psi_\mu}$. If instead the combination winds an integer number
of times, $\Theta_\mu=2\pi n$ with $n\neq0$, the average vanishes. Let us observe that,
when every combination is either locked or winding in every window, all the offsets are
multiples of $2\pi$, since all the phases start from zero, and, consequently, the sine
overlaps vanish. Finally, the single-site averages are obtained from the same expression
with $\phi=\theta_i$.

\subsection{Three sublattices}
\begin{figure}[t]
  \centering
  \includegraphics[width=\columnwidth]{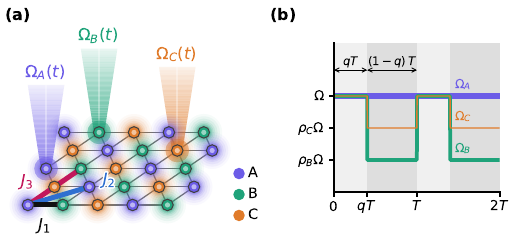}
  \caption{The two-window protocol on three sublattices.
    (a) Triangular lattice with sublattices $A$, $B$ and $C$, addressed by
    independent Rabi drives $\Omega_A(t)$, $\Omega_B(t)$ and $\Omega_C(t)$;
    $J_1$, $J_2$ and $J_3$ mark the native couplings of the first three
    neighbour shells.
    (b) Ideal drives over two periods for $\rho_B=1/3$ and $\rho_C=2/3$: all
    sublattices at $\Omega$ during the first window (light shading), $B$ and
    $C$ at $\rho_B\Omega$ and $\rho_C\Omega$ during the second (dark
    shading).}
  \label{fig:triangular}
\end{figure}

Let us now consider a lattice with three sublattices $A$, $B$ and $C$, such as the
triangular lattice [Fig.~\ref{fig:triangular}(a)]. As in the bipartite case, in the
first window all the sites are driven at $\Omega$, with $2\Omega qT=2\pi k_1$, whereas
in the second window the sublattices $A$, $B$ and $C$ are driven at $\Omega$,
$\rho_B\Omega$ and $\rho_C\Omega$, respectively. We write $\Omega(1-q)T=\pi S$ and we
choose $\rho_s=(b_s-a_s)/S$ for $s=B,C$, where $a_s$ and $b_s$ are positive integers
with $a_s+b_s=S$. With this choice, in the second window the phase differences and the
phase sums of the three pairs of sublattices advance by
\begin{equation}
  \begin{aligned}
    \Theta^{-}_{As}&=2\pi a_s, &\Theta^{+}_{As}&=2\pi b_s,\\
    \Theta^{-}_{BC}&=2\pi(b_B-b_C), &\Theta^{+}_{BC}&=2\pi(b_B+b_C-S),
  \end{aligned}
  \label{eq:three-advances}
\end{equation}
while the phase sums within $A$ and within $s$ advance by $2\pi S$ and
$2\pi(b_s-a_s)$, respectively. Therefore, all these combinations wind provided that
$b_B\neq b_C$, $b_B+b_C\neq S$ and $a_s\neq b_s$. This is the case, for instance, for
$S=6$, $\rho_B=1/3$ and $\rho_C=2/3$ [Fig.~\ref{fig:triangular}(b)]. As a result, the
bonds between different sublattices acquire the weight $q=k_1/N$, with $N=k_1+S$,
whereas the bonds within the same sublattice retain the weight $1$, as in
Eq.~\eqref{eq:two-window-weights}. As in the bipartite case, cyclicity requires $N$ to
be even, and the single-site averages vanish if $k_1$ is even as well. In particular, on
the triangular lattice the first and the third neighbour shells connect sites of
different sublattices, whereas the second one connects sites of the same sublattice.
For van der Waals interactions we thus obtain $K_2/K_1=1/(27q)$.

\subsection{More windows}
Let us now show that a third window can be used to lock the phase sum of a pair, instead
of making it wind. This is achieved by driving the two sites of the pair at opposite
rates. Let us assume that the pair co-rotates for a fraction $p_-$ of the period,
counter-rotates for a fraction $p_+$, and winds for the remaining time. Then
$c^-_{ij}=p_-$ and $c^+_{ij}=p_+$ and, from Eqs.~\eqref{eq:H0-ising} and
\eqref{eq:dictionary}, the Ising bond becomes
\begin{equation}
  \frac{J_{ij}}{8}\Bigl[(p_-+p_+)\,\hat\sigma^z_i\hat\sigma^z_j
  +(p_--p_+)\,\hat\sigma^y_i\hat\sigma^y_j\Bigr].
  \label{eq:resonance-windows}
\end{equation}
Therefore, the additional window controls the weight and the anisotropy of the bond. In particular, for $p_-+p_+=1$ the $\hat\sigma^z_i\hat\sigma^z_j$ coupling
remains equal to $J_{ij}/8$, whereas the $\hat\sigma^y_i\hat\sigma^y_j$ coupling,
$(2p_--1)J_{ij}/8$, can be tuned between $-J_{ij}/8$ and $J_{ij}/8$. At $p_-=1/2$ it
vanishes and we recover an Ising bond.

In addition, when more than two sublattices are present, different pairs can be locked
in different windows. For instance, with three sublattices and three windows, locking
$A$ with $B$ in the first window, $B$ with $C$ in the second one and $A$ with $C$ in the
third one gives the independent weights $w_{AB}=p_1$, $w_{BC}=p_2$ and $w_{AC}=p_3$. Let
us observe, however, that such constructions are subject to three constraints. The first
one is that the fractions sum to one, so that the weights of bonds locked in different
windows sum to at most one. Consequently, several weights of order one can be obtained
only if the corresponding bonds share their locked windows, as is the case for the bonds
between sublattices in the two-window protocol. The second one is that the winding
conditions force the fractions to be rational, on a grid which becomes finer as the
period increases. The third one is that every combination which is not locked must wind in every window. Therefore, a larger number of windows requires a longer period and,
consequently, a larger expansion parameter $\lambda T$ (Sec.~\ref{sec:validity}).

\subsection{Arbitrary weights}
Finally, let us remark that the same rules hold for any number of sublattices and of
windows. In the limit in which every atom has its own independent drive, each window can
lock an arbitrary partition of the atoms into groups driven at a common rate, and
$w_{ij}$ is the fraction of the period that atoms $i$ and $j$ spend in the same group.
In particular, by locking a single bond per window we already obtain any set of weights
with $\sum_{i<j}w_{ij}\le1$. Hence, in principle, every reweighting of the native
interaction graph can be reached, up to a common factor that decreases with the number of bonds. The experimental cost, however,
grows accordingly. One needs a control channel per atom, as many distinct and
commensurate drive amplitudes as the number of groups, and a number of windows which
increases with the number of independent weights and, with it, the period and the
expansion parameter.

\end{document}